# Hit selection in high-content screens via maxSSMD integrating multiple imaging responses

**Xiaohua Douglas Zhang**

*Department of Biostatistics, College of Public Health, University of Kentucky, Lexington, KY, USA*

Short title: maxSSMD for hit selection in HCS

## Abstract

High-content screens record many imaging responses per well, yet hits are usually called on one. We apply the maximized strictly standardized mean difference (maxSSMD) of a linear combination to hit selection in a varicella-zoster virus siRNA confirmatory screen in which each of 632 siRNAs was tested on six replicate plates and paired with the negative-control mean of each plate. Because several of the seven responses are near-duplicates, responses were removed stepwise until every variance inflation factor was below 10, leaving five. They were combined along a direction fixed by the target control (approach 1), which asks whether an siRNA acts like the target, and along the direction maximizing each siRNA's own SSMD (approach 2), which asks whether it differs from the negative control. Unlike existing multivariate distance scores, which give unsigned magnitudes, and similarity scores, which rank treatments by the shape of their profile irrespective of its magnitude and consistency, both approaches report a signed SSMD scaled by each siRNA's own replicate variation, together with a fold change along the same direction. Every SSMD is read with its linked area under the receiver operating characteristic curve (AUROC), $\Phi(|\text{SSMD}|)$ under normality. The target direction separated the target control from the negative control better than any single response (SSMD −2.40 and −2.12 on the two source plates, AUROC 0.992 and 0.983, against −1.12 and −0.14 for the primary endpoint) and was consistent between them (cosine 0.94). Hits were selected by cutoffs on SSMD and fold change (1.2), with false discovery rates (FDRs) estimated from a sign-flip permutation null. At $\text{SSMD} \leq -3$ ($\text{AUROC} \geq 0.9987$), approach 1 selected 25 siRNAs at an estimated FDR of 2.4% and approach 2 selected 206 at 2.0%, against 4 and 5 at 5.1% and 5.3% for the two major single responses.

*Keywords: strictly standardized mean difference; hit selection; high-content screening; AUROC; false discovery rate.*

# 1. Introduction

High-content screening couples automated microscopy with quantitative image analysis to record many morphological and intensity features in every well, so that each perturbation in an RNAi, CRISPR or small-molecule library is characterized by a multidimensional phenotypic profile rather than by one number [1-3]. Hit selection, the decision of which perturbations are followed up, nevertheless remains largely univariate: a single readout is nominated in advance, each well or perturbation is compared with negative controls on that readout, and the remaining features serve at most as filters [4, 5]. Two streams of work have tried to use more of the profile. Multivariate distance scores, such as Hotelling’s $T^2$ and Mahalanobis-type distances of a treatment profile from the control distribution, flag treatments that differ from controls in any direction [6-8]. Similarity scores, in turn, rank treatments by how closely their profile resembles that of a reference perturbation [6]. Neither reports an effect size with a familiar scale, a confidence interval, and thresholds that a biologist already knows how to read.

The strictly standardized mean difference (SSMD) was developed for exactly this purpose in single-readout RNAi screens. It measures the mean of the difference between a perturbation and the negative control relative to the variability of that difference, has a probabilistic interpretation, and comes with false discovery and false nondiscovery rate procedures and effect-size classes that have been used for hit selection in screens with and without replicates [9-13]. Its link to classification performance through the area under the receiver operating characteristic curve (AUROC), $\text{AUROC} = \Phi(\text{SSMD})$ under normality, connects the effect size to the metrics used for machine-learning classifiers [14, 15]. The two quantities are complementary: AUROC, the probability that an observation from one population scores above an observation from the other, describes how well a score ranks the two populations, whereas SSMD describes how strongly they differ relative to the variability of their difference. A companion article extends SSMD to a linear combination of readouts and shows that its magnitude is maximized in closed form at the direction given by the inverse covariance of the difference times the mean difference [16]. Because AUROC increases with SSMD under normality, and its guaranteed lower bound increases with SSMD for unimodal distributions, the same direction maximizes AUROC among linear combinations [16]. For paired cases, the covariance of the difference retains the cross-covariance between the paired members, and the maximal SSMD has an exact interval from Hotelling’s $T^2$ and the noncentral F distribution [16]. A second companion article applied the maximized SSMD (maxSSMD) to quality control (QC) of the screen analyzed here, combining seven responses so that the direction and the quality measure coincide [17], and reported each SSMD with its linked AUROC.

This article takes the third step, from QC to hit selection, and in doing so meets three problems that do not arise for plate-level QC. The first is the design. In a screen with replicate plates, each perturbation is usually measured once on each of several plates, and plate-to-plate variation, if left in the data, inflates the replicate variance of every perturbation and can shift whole plates relative to the controls. The natural remedy is the paired difference between each sample well and the negative controls on the same plate [10, 11], which is situation (c) of the companion article [16]. The second problem is the question being asked. A perturbation can be of interest because it changes the phenotype in any way, or because it changes it in the way that a known reference perturbation does; the first calls for a direction fitted to each perturbation, the second for a direction fixed in advance by a target control. The two lead to different statistics with different sampling laws. The third problem is the criterion for hit selection. With a handful of replicates per perturbation, a test against the exact null of no difference declares significant any small but consistent departure from the control, and a statistic that accumulates evidence over several responses does so all the more readily; significance alone is therefore a poor guide to which perturbations matter. SSMD-based hit selection uses the effect size instead, and the dual-flashlight plot combines it with the average fold change, so that a hit must be both consistent across replicates and large enough to matter [10, 11, 18]. Through its linked AUROC, the effect size also has a direct reading as a ranking probability, one that cannot be estimated usefully from ranks alone when a perturbation has only a handful of replicates. Carrying this criterion to a linear combination of responses raises two further questions: how the coefficients of the combination are to be read, and what a fold change means along a combined direction.

The present study addresses these problems on the varicella-zoster virus (VZV) siRNA confirmatory screen used in the companion QC article [17]. We first illustrate plate-to-plate variation of the negative control, which motivates the paired difference. Because the seven responses used for QC include near-duplicate readouts, whose collinearity makes the inverse covariance on which every maxSSMD direction rests unstable and turns the target direction into a contrast among near-duplicates, we then reduce the response set by stepwise elimination on the variance inflation factor (VIF) of the pooled replicate covariance. On the retained responses, we implement two maxSSMD approaches: approach 1, which fixes the direction by the paired differences between the target control and the negative control on the same plates, and approach 2, which fits the SSMD-maximizing direction to each siRNA. We show how well the target direction separates the target control from the negative control and how its coefficients describe the contributions of individual responses. Hits are then selected under both approaches, and on two major single responses for comparison, by cutoffs of SSMD and average fold change, with false discovery rates (FDRs) estimated from an exact sign-flip permutation null. Throughout, the results on the full seven-response set are given for reference. As in the two companion articles [16, 17], each SSMD is reported together with its linked AUROC. Finally, we discuss how the two approaches differ in method from the multivariate distance and similarity scores. The screen serves as a worked example; the procedure is intended for high-content screens generally.

# 2. Materials and Methods

Two maxSSMD approaches are used, which differ in how the direction of the linear combination is chosen. Approach 1 fixes the direction in advance by the target control and asks whether an siRNA changes the phenotype in the way the target control does (Section 2.5). Approach 2 fits the SSMD-maximizing direction to each siRNA and asks whether the siRNA differs from the negative control in any linear combination of the responses (Section 2.6). Both approaches are built on the same paired differences and both invert a covariance matrix, so what they share is described before the approaches themselves: the screen and its controls (Section 2.1), the responses (Section 2.2), the paired differences and their pooled covariance (Section 2.3) and the reduction of the response set (Section 2.4). The single-response comparators (Section 2.7), the illustration of plate-to-plate variation (Section 2.8), hit selection with its false discovery rate (Section 2.9) and the SSMD-derived AUROC (Section 2.10) follow.

## 2.1 Screen design, controls and data

The demonstrating dataset is the VZV siRNA confirmatory screen described in the companion QC article [17]. siRNAs selected as actives in a primary screen were reverse-transfected at 25 nM into MRC-5 human lung fibroblasts in 384-well plates, infected with VZV twenty-four hours later and incubated for a further 48 h; cells were then fixed, immunostained for viral glycoprotein H (gH) and counterstained with a nuclear dye, and the plates were read on a scanning laser cytometer [19]. Two source plates, denoted A and B, each gave rise to six replicate experimental plates, numbered 1 to 12 in barcode order (source plate A: plates 2, 4, 5, 9, 10 and 11; source plate B: plates 1, 3, 6, 7, 8 and 12). Each siRNA therefore occupies the same well position on six replicate plates. In total 632 identified siRNAs were tested, 320 on source plate A and 312 on source plate B; eight further positions on source plate B carry no siRNA identifier in the data file and were excluded, so that 3792 sample wells enter the analysis.

Every plate carries eighteen Luciferase + VZV wells and eighteen Orf51.1 + VZV wells. Luciferase + VZV, infected cells transfected with a non-targeting siRNA, is the negative control, against which every siRNA is compared. Orf51.1 + VZV, infected cells transfected with an siRNA against the viral gene ORF51, which encodes the origin-binding protein required for viral DNA replication, is the target control: it is the reference perturbation whose phenotype approach 1 (Section 2.5) seeks to recognize among the siRNAs. Hereafter, Luciferase + VZV and Orf51.1 + VZV are referred to only as the negative control and the target control. The uninfected control wells, used for QC in the companion article [17], are not used.

## 2.2 Responses and preprocessing

The seven candidate responses are those fixed for QC on biological and arithmetic grounds in the companion article [17]: the nuclear count Nuclei.No.of.Objects.405nm and the six gH readouts gH.No.Obj.488nm, gH.Total.2.Area.488nm, gH.TotTot.Int, gH.Total.2.Peak.Int.488nm, gH.Total.2.Peak.Int.Bsln.488 and gH.Med.2.Peak.Int.488nm. The two major responses of the screen, against which the multivariate approaches are compared, are the primary infection endpoint gH.TotTot.Int, the total integrated gH intensity, and the infected area gH.Total.2.Area.488nm. Starting from the responses used for QC keeps the two steps on one scale; the subset that enters the multivariate approaches is then chosen by the VIF. As in the companion article [17], non-positive values were replaced within each plate by one half of the smallest positive value of that response on that plate, and all responses were $\log_2$-transformed, so that a difference of two $\log_2$ values is the $\log_2$ of their ratio.

No adjustment for well position was made. Positional normalizations such as the B score [5, 20] estimate row and column effects from the sample wells on the assumption that most of them are inactive, which is reasonable in a primary screen. In a confirmatory screen, the tested siRNAs were selected because they were active, and they are placed according to the library layout, so a positional pattern among the sample wells is likely to reflect the arrangement of effective siRNAs rather than systematic error, and removing it would remove biological signal. The paired difference removes plate-level effects shared with the negative controls; differences tied to position within the plate are left in the data.

### 2.3 Paired differences and their covariance

Let $\mathbf{X}_{ip}$ denote the vector of the $k$ $(k = 7)$ $\log_2$ responses of siRNA $i$ on plate $p$, and $\overline{\mathbf{C}}_p$ the mean vector of the eighteen negative-control wells on the same plate. The paired difference is

$$\boldsymbol{d}_{ip} = \mathbf{X}_{ip} - \overline{\mathbf{C}}_p,$$

and each siRNA contributes $n_i = 6$ such differences, one per replicate plate, with mean $\overline{\boldsymbol{d}}_i$. Pairing on the plate makes this situation (c) of the companion theory article [16]: the difference is formed within a plate, so plate effects shared by the siRNA well and the negative controls cancel, and its covariance is the covariance of the difference rather than the sum of two group covariances.

With six replicates, the covariance of a single siRNA's differences cannot be estimated from that siRNA alone: for seven responses it is singular, and a one-sample Hotelling statistic requires more replicates than responses. The covariance was therefore pooled across siRNAs on the assumption that the replicate covariance of the paired difference is common to all siRNAs:

$$\boldsymbol{S} = \frac{1}{\nu} \sum_i \sum_p \left(\boldsymbol{d}_{ip} - \overline{\boldsymbol{d}}_i\right)\left(\boldsymbol{d}_{ip} - \overline{\boldsymbol{d}}_i\right)^{\mathrm{T}}, \quad \nu = \sum_i (n_i - 1).$$

The estimate rests on $\nu = 3160$ degrees of freedom and, under normality, is independent of every siRNA’s mean difference. Following the dispersion rule of the companion QC article [17], siRNAs whose log trace of the within-siRNA covariance had a MAD-scaled z-score above 5 were to be excluded from the pooling; the largest z-score was 4.28 for the seven responses and 4.37 for the five retained after variable reduction (Section 2.4), and none was excluded. The pooled covariance defines the direction of approach 2 (Section 2.6) and the scale on which the coefficients of both approaches are reported; the SSMD used for hit selection is computed from each siRNA’s own replicates (Section 2.9).

## 2.4 Stepwise variable reduction by variance inflation factor

Several of the seven responses are near-duplicates. The summed peak intensity, the object count and the baseline-corrected summed peak intensity are sums over the same gH objects, and the total integrated intensity and the infected area both scale with the infected area of the well, so their replicate variation is shared to a large extent. Every maxSSMD direction in this article is computed through an inverse covariance, the pooled covariance $\boldsymbol{S}$ for approach 2 (Section 2.6) and the covariance of the target-control differences for approach 1 (Section 2.5), and near-collinearity among the responses makes these inverses unstable: the coefficients of near-duplicate responses become large and of opposite sign, and the direction turns into a contrast among them whose individual weights are poorly determined. The response set was therefore reduced before the maxSSMD analysis.

Collinearity was measured by the VIF of each response, computed from the pooled replicate covariance $\boldsymbol{S}$ of the paired differences (Section 2.3). With $\boldsymbol{R}$ the correlation matrix obtained from $\boldsymbol{S}$, the VIF of response $j$ is the $j$-th diagonal element of $\boldsymbol{R}^{-1}$, equivalently $1/(1 - R^2_j)$, where $\mathrm{R}^2_j$ is the squared multiple correlation of the replicate deviations of response $j$ with those of the other responses. The pooled covariance was chosen because it is the covariance that the siRNA-specific directions invert and, under normality, is independent of every siRNA's mean difference and of the target-control contrast, so the reduction does not use the effects on which hits are later selected. Variables were removed stepwise: at each step, the VIF of every remaining response was computed, the response with the largest VIF was removed if that VIF was 10 or more, and the VIFs were recomputed on the remaining set. The procedure stopped when every VIF was below 10, that is, when no response had more than 90% of its replicate variation predicted by the others. The cutoff of 10 is the common rule of thumb; cutoffs from 4 to 10 are in use [21]. A stricter cutoff of 5 was also examined for comparison (Section 3.2). As a check, the same stepwise procedure was applied to the covariance of the target-control paired differences.

All subsequent multivariate analyses, the target directions and their coefficients, the pooled covariance, approaches 1 and 2 and the sign-flip null, use the retained responses only, so that $k$ in Sections 2.5 and 2.6 is the number of retained responses. The single-response comparators gH.TotTot.Int and gH.Total.2.Area.488nm are scored on their own paired differences whether or not they are retained, and the sign of approach 2 is taken from the change in gH.TotTot.Int as described in Section 2.6. For reference, every multivariate quantity was also computed on all seven responses.

## 2.5 Approach 1: a direction fixed by the target control

Approach 1 asks whether an siRNA changes the phenotype in the way the target control does. The direction is estimated not from the siRNA but from the paired differences between each target-control well and the negative-control mean on its own plate, $\mathbf{\Delta}_{Tw} = \mathbf{X}_w - \overline{\mathbf{C}}_{p(w)}$. With $\overline{\mathbf{\Delta}}_T$ and $\mathbf{S}_T$ their mean and covariance, the target direction is the maxSSMD direction of the target-control contrast,

$$\boldsymbol{\beta}_T = -\boldsymbol{S}_T^{-1}\overline{\boldsymbol{\Delta}}_T,$$

and its maximal SSMD, $\sqrt{\overline{\boldsymbol{\Delta}}_T^{\mathrm{T}}\boldsymbol{S}_T^{-1}\overline{\boldsymbol{\Delta}}_T}$, measures how well the target control is separated from the negative control by the retained responses, with an exact interval from the one-sample Hotelling statistic on $n_T - 1$ degrees of freedom (Zhang[16], Section 2.5). Because the strength of the target control varies between plates (Section 3.3), the direction was matched to the plates on which each siRNA was tested: it was estimated separately for each source plate from the 108 target-control wells on its six replicate plates, so that an siRNA and the target control from which its direction is derived share the same plates. A single direction estimated from all twelve plates was also computed, for comparison with the source-plate directions (Section 3.3) and for the SSMD of the target control in Table 2. The direction is oriented so that the target control has a negative SSMD along it, the same sign as its SSMD on the two major responses, gH.TotTot.Int and gH.Total.2.Area.488nm.

With the direction fixed, the score of siRNA $i$ on plate $p$ is the projection of its paired difference on the target direction, normalized to unit length on the $\log_2$ scale; a negative score indicates an siRNA that moves the responses in the direction of the target control, and a positive score one that moves them the opposite way. Because the direction of the target control is fitted to the same wells on which its SSMD is measured, the plug-in maximal SSMD of the target control, $\hat{D}_T$, is biased away from zero; it is reported with the bias-corrected estimate $\sqrt{\max(\frac{n_T-k-2}{n_T-1}\hat{D}^2 - \frac{k}{n_T}, 0)}$, with $n_T = 108$ and $k = 5$ retained responses [16]. An siRNA’s direction is estimated from wells other than its own, so its score involves no such selection, and its SSMD is computed from its own six scores (Section 2.9).

## 2.6 Approach 2: the siRNA-specific maximal SSMD

Approach 2 asks whether an siRNA differs from the negative control in any linear combination of the retained responses. For the score $L = \boldsymbol{\beta}^{\mathrm{T}}\boldsymbol{d}$, the SSMD of siRNA $i$ is $\boldsymbol{\beta}^{\mathrm{T}}\overline{\boldsymbol{d}}_i/\sqrt{\boldsymbol{\beta}^{\mathrm{T}}\boldsymbol{S}\boldsymbol{\beta}}$, and its magnitude is maximized at $\boldsymbol{\beta}_i^* \propto \boldsymbol{S}^{-1}\overline{\boldsymbol{d}}_i$ (Zhang [16], Section 2.2), with maximal value

$$\widehat{SSMD}_i^* = \sqrt{\hat{D}_i^2}, \quad \hat{D}_i^2 = \overline{\boldsymbol{d}}_i^{\mathrm{T}}\boldsymbol{S}^{-1}\overline{\boldsymbol{d}}_i.$$

The direction is specific to each siRNA, and its coefficients, reported on the scale of the pooled standard deviations and normalized to unit length, describe which responses drive the siRNA’s difference from the control. Because the maximal SSMD is a magnitude, it carries no sign; its direction is read from the coefficients.

Because the direction is fitted to the siRNA’s own differences, the plug-in maximal SSMD is biased upward, by about $k/n_i$ in the square for an siRNA with no effect [16]. For hit selection, each siRNA’s paired differences are projected on its own direction, normalized to unit length on the $\log_2$ scale and signed by the change in gH.TotTot.Int, and the SSMD is computed from the six projected differences (Section 2.9); the optimism of the fitted direction is carried into the sign-flip null, which refits the direction in the same way.

## 2.7 Single-response comparators

For each single response, the score is the special case of approach 1 in which the direction is the coordinate vector of that response, so that the single-response and multivariate scores share the same paired differences and differ only in the direction. The two single responses compared are the two major responses of the screen, gH.TotTot.Int and gH.Total.2.Area.488nm. The infected area is removed from the multivariate set by the variable reduction (Section 3.2) but is kept as a comparator, since it is one of the two readouts on which hits in this screen would otherwise be called.

## 2.8 Plate-to-plate variation

Plate-to-plate variation was illustrated by plate-well series plots of the responses on the original and the $\log_2$ scale. For each response, the plate means of the eighteen negative-control wells were compared across the twelve plates by one-way analysis of variance (11 and 204 degrees of freedom), on both scales.

## 2.9 SSMD-based hit selection, sign-flip false discovery rate and dual-flashlight plots

Hits were selected by SSMD-based cutoffs taken from the SSMD classification of effect sizes [11], so that the four scores can be compared on one familiar scale. Two cutoffs are used as examples: SSMD $\leq -3$, the boundary of very strong effects, and SSMD $\leq -2$, the boundary of strong effects. As in the dual-flashlight approach [11, 18], each SSMD cutoff is combined with a cutoff on the mean difference, so that an siRNA is selected only when its effect is both consistent and large: a down-regulated hit must also have a mean projected paired difference at or below $-\log_2(1.2) = -0.263$, a reduction of at least 1.2-fold on the original scale, and an up-regulated hit a mean at or above $\log_2(1.2)$. For this selection, the SSMD of each score is the classical replicate-based SSMD [11, 22]: each siRNA’s six paired differences are projected on the score’s direction, normalized to unit length on the $\log_2$ scale, and the SSMD is the mean of the six projected differences divided by their standard deviation. The direction is the coordinate direction for the single responses, the source-plate target direction for approach 1 and, for approach 2, the siRNA-specific maxSSMD direction $\boldsymbol{S}^{-1}$ times the siRNA’s mean paired difference. Each siRNA’s SSMD therefore reflects the consistency of its own effect across the six replicate plates. All scores were oriented so that a negative value denotes a reduction or a target-like change: the single-response SSMDs are used as they are; the SSMD along the target direction is used as it is, since the direction is already oriented so that the target control is negative; and the direction of approach 2, which is otherwise unsigned, is given the sign of the siRNA’s mean paired difference in gH.TotTot.Int.

For each score, the control SSMD is the SSMD of the target control, measured on the 216 target-control wells paired with their plates’ negative-control means. For the single responses, it is the paired SSMD with a noncentral t interval on 215 degrees of freedom. For approach 2, the target control is scored exactly as an siRNA is: its paired differences are projected on the direction given by the inverse of the pooled siRNA covariance $\mathbf{S}$ times their mean, signed by the change in gH.TotTot.Int, and the SSMD is reported with a noncentral $t$ interval on 215 degrees of freedom. For approach 1, it is the maximal SSMD of the target-control contrast on its own covariance, estimated from all twelve plates, with the exact interval from the one-sample Hotelling statistic.

The false discovery rate was estimated from a sign-flip permutation null. Under the null hypothesis that an siRNA has no effect, its six paired differences are exchangeable in sign, so every one of the $2^6 = 64$ sign patterns was applied to each siRNA’s differences and each score was recomputed from the sign-flipped differences, with the same target directions and, for approach 2, with the siRNA-specific direction refitted to the flipped differences using the same pooled covariance, giving 40,448 null values per score and the exact permutation distribution at the screen’s replicate count. The FDR at a threshold $t$ was estimated as $m\,F_0(t)/R(t)$, where $m = 632$, $F_0(t)$ is the fraction of null values at or below $t$ and $R(t)$ is the number of siRNAs at or below $t$; the estimate is conservative in assuming that every siRNA is null. When hits are selected by an SSMD cutoff together with the fold-change cutoff, the null values and the siRNAs are counted only if they pass both, the mean of each null value being recomputed from the same sign-flipped differences. Because the 64 sign patterns include the identity, every selected siRNA contributes itself to the null, so the estimate cannot fall below 1/64 = 1.6%. The FDR among the top 20 is the same estimate at the score of the twentieth-ranked siRNA among those that pass the fold-change cutoff.

Dual-flashlight plots display, for each score, the SSMD against the mean difference [11, 18]. The SSMD plotted is the score used for hit selection above, and the mean difference is the mean of the six projected paired differences along the same unit-length direction, the quantity to which the fold-change cutoff is applied, so that the hits selected at SSMD $\leq -3$ occupy the region bounded by the SSMD cutoff and the fold-change cutoff in the plot. Hits are marked as down-regulated (SSMD $\leq -3$ and mean $\leq -\log_2(1.2)$) or up-regulated (SSMD $\geq 3$ and mean $\geq$ $\log_2(1.2)$). For the single responses, the mean is a $\log_2$ fold change, and the cutoff is a 1.2-fold change in that response. For approaches 1 and 2, the mean is taken along a direction normalized to unit length on the $\log_2$ scale, so it is a combined $\log_2$ change across the retained responses rather than a fold change in any one of them; the same cutoff is applied to it so that the four scores are selected by one rule, and its consequences for approach 1 are examined in Section 3.4.

## 2.10 SSMD-derived AUROC

Every SSMD in this article is read together with its linked AUROC, as in the companion articles [16, 17]. For a score formed from the paired difference, $\Phi(\text{SSMD})$ is, under normality, the probability that the score of a well of the perturbation lies above the negative-control mean of its own plate, which is the paired form of the identity $\text{AUROC} = \Phi(\text{SSMD})$ [14-16]. Because a reduction or a target-like change is negative here, the AUROC was computed as $\Phi(-\text{SSMD})$ for down-regulation, the probability that a well of the perturbation scores below the negative reference of its plate, and as $\Phi(\text{SSMD})$ for up-regulation; a value of 0.5 denotes no separation. Intervals for the AUROC of the target control were obtained by applying $\Phi$ to the endpoints of the interval for its SSMD. On this scale, the cutoffs $|\text{SSMD}| \geq 2$ and $|\text{SSMD}| \geq 3$ of Section 2.9 correspond to $\text{AUROC} \geq 0.9772$ and $\text{AUROC} \geq 0.9987$. Without normality, an SSMD of 2 or 3 in magnitude still guarantees an AUROC of at least 0.944 or 0.975 when the difference is symmetric and unimodal, and of at least 0.889 or 0.951 when it is unimodal (Zhang[16], Table 1). As a check on the normal model, the SSMD-derived AUROC was compared with its empirical counterpart: for the target control, the proportion of its paired differences that are below zero, and for the plate-level contrasts of Section 3.3, which compare the target-control and negative-control wells of a plate as two groups, the Mann–Whitney estimate. For an siRNA, the empirical counterpart is the proportion of its six projected differences that are below zero; it takes only seven values and was used to count the siRNAs whose six replicates all lie below the negative reference.

### 2.11 Implementation

All analyses were implemented in base R (version 4.3) and, independently, in Python using NumPy and SciPy. Confidence intervals based on the noncentral t and F distributions were obtained by numerically inverting the corresponding distribution functions (pt and pf in R; scipy.stats.nct and scipy.stats.ncf in Python) with a root-finding algorithm. The two implementations select the same responses, yield per-siRNA SSMDs and means that agree to within $10^{-11}$, and each reproduces every quantity reported below from the screen data file. The R code is available in the file “maxSSMD_HCS_hitSelection.R” at https://github.com/xhdouglas/maxSSMD.

## 3. Results

### 3.1 Illustration of plate-to-plate variation

The means of the negative control are well known to vary considerably from plate to plate in high-content screens, and for that reason hits are commonly selected on the paired difference between each tested well and the mean of the negative-control wells on the same plate [10, 11]. Figure 1 illustrates this variation in the present screen for the infected area gH.Total.2.Area.488nm.

On the original scale (Figure 1a), the plate means of the eighteen negative-control wells range from 0.600 million on plate 4 to 0.838 million on plate 6, a 40% difference between the lowest and the highest plate (coefficient of variation 10.8%). One-way analysis of variance rejects equality of the twelve plate means of the negative control ($F = 3.00$ on 11 and 204 degrees of freedom, $p = 0.001$), and the standard deviation of the plate means, 0.077 million, is 1.7 times the 0.044 million expected from within-plate variation alone. A hit call made on the raw response would therefore depend in part on the plate on which an siRNA happened to be tested. The $\log_2$ transformation used in the analysis (Section 2.2) makes the plate effects additive but does not remove them (Figure 1b): the plate means of the negative control still differ ($F = 1.89$, $p = 0.043$). Subtracting the negative-control mean of the plate on the $\log_2$ scale removes the shift that the controls and the sample wells on that plate share, which is the basis of the paired difference of Section 2.3.

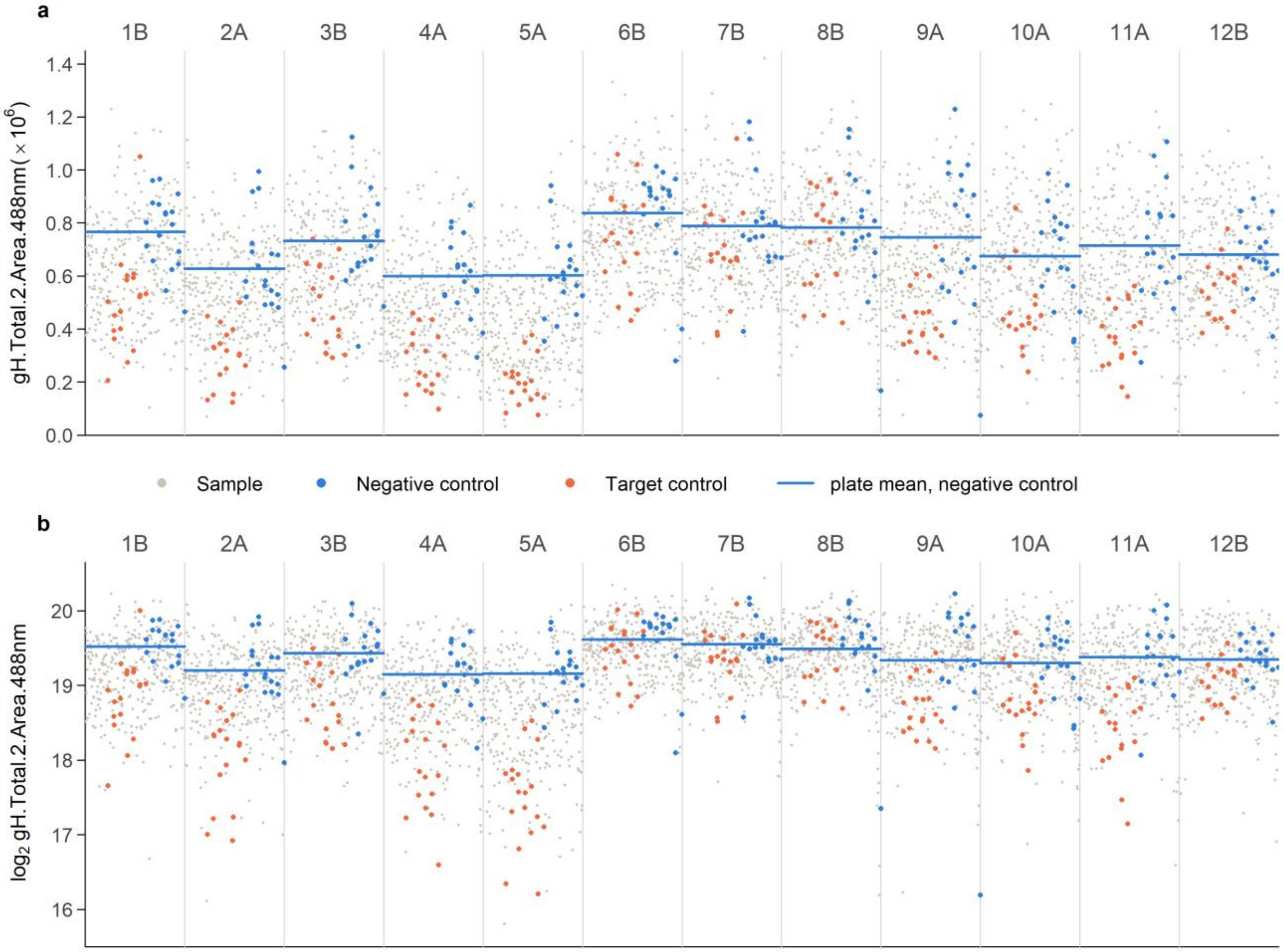

Figure 1. Illustration of plate-to-plate variation in the infected area gH.Total.2.Area.488nm. Plate-well series on the original scale (a) and on the $\log_2$ scale (b) for the sample wells (gray), the negative control (blue) and the target control (orange) on the twelve plates; within each plate, wells are ordered by row and then by column, and the label above each plate gives its number and source plate. Solid lines mark the plate mean of the negative control. Two sample wells with $\log_2$ values below 15.5 lie outside panel b.

The same analysis of variance rejects equal plate means of the negative control for the nuclear count and for the gH object count and the three peak-intensity responses ($p < 10^{-7}$ on both scales). The exception is the primary endpoint gH.TotTot.Int, whose negative-control plate means vary no more than what within-plate noise would produce ($p = 0.75$ on the original scale and $p = 0.97$ on the $\log_2$ scale); for this response, pairing is expected to make little difference, but it is applied to every response so that the multivariate approaches combine differences formed in the same way.

## 3.2 Collinearity and stepwise variable reduction

The paired differences of the seven responses are highly collinear (Figure 2a). In the pooled replicate covariance, the object count and the summed peak intensity are correlated at 0.987, the summed peak intensity and its baseline-corrected version at 0.958, and the infected area and the total integrated intensity at 0.936, and the condition number of the covariance is $2.2 \times 10^3$. The VIFs of the object count and the summed peak intensity are 252 and 343, those of the infected area, the baseline-corrected intensity and the total integrated intensity are 30.5, 30.0 and 20.7, and only the nuclear count (1.09) and the median peak intensity (4.11) are below the cutoff (Table 1, Figure 2b).

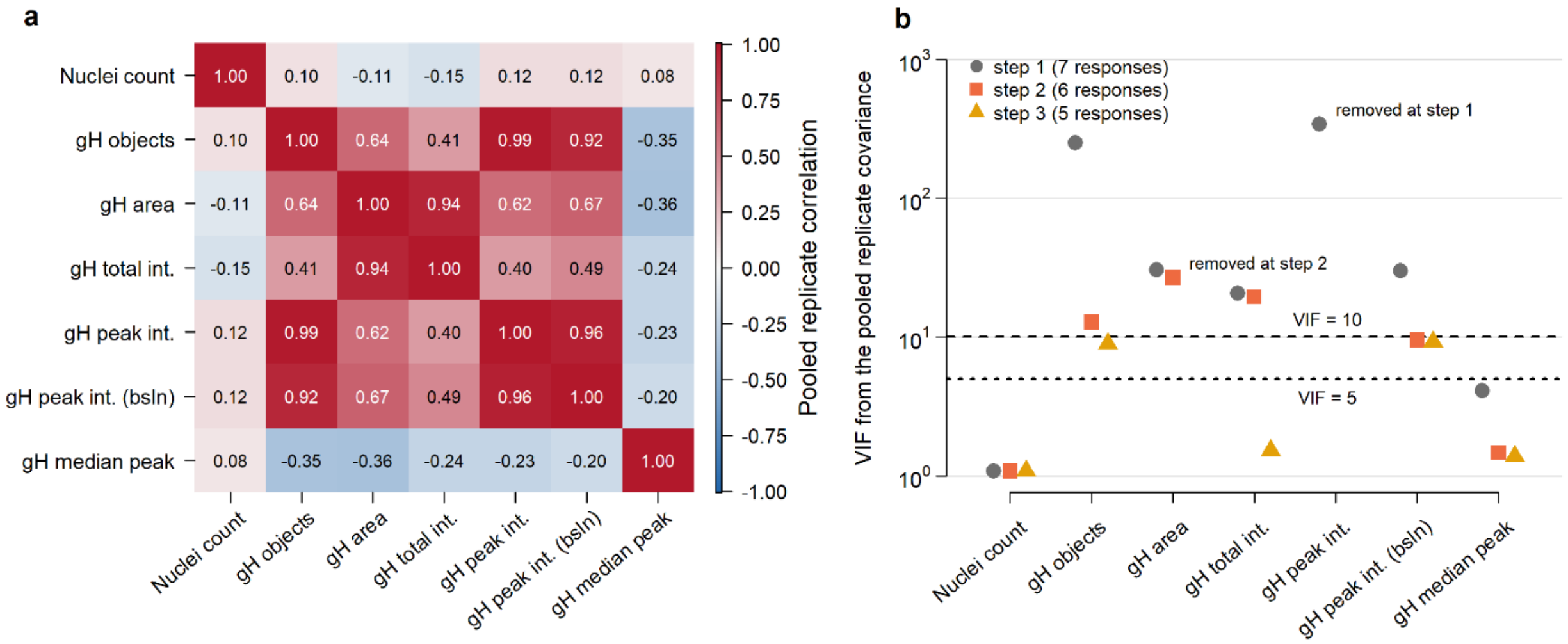

Figure 2. Collinearity of the seven responses and stepwise variable reduction. (a) Correlation matrix of the pooled replicate covariance of the paired differences (3160 degrees of freedom). (b) Variance inflation factor of each response, on a logarithmic scale, at each step of the reduction; the response with the largest VIF is removed at each step until every VIF is below the cutoff 10 (dashed line); the dotted line marks the stricter cutoff 5, under which the baseline-corrected summed peak intensity, with a VIF of 9.28 at step 3, would also be removed. The summed peak intensity is removed at step 1 and the infected area at step 2, and the five remaining responses are retained.

The stepwise reduction removed two responses. At the first step, the summed peak intensity, with the largest VIF, was removed; this alone lowered the VIF of the object count from 252 to 12.8 and that of the baseline-corrected intensity from 30.0 to 9.5, since the summed peak intensity had been the response through which the two were collinear. At the second step, the infected area (VIF 26.9) was removed, which lowered the VIF of the total integrated intensity from 19.4 to 1.52. Every VIF was then below 10 and the procedure stopped. The five retained responses are the nuclear count, the object count, the total integrated intensity, the baseline-corrected summed peak intensity and the median peak intensity. The nuclear count, the total integrated intensity and the median peak intensity have VIFs of 1.09, 1.52 and 1.39; the object count and the baseline-corrected intensity, which remain correlated at 0.923, have VIFs of 8.96 and 9.28, and no other pair of retained responses is correlated above 0.50. The condition number of the covariance of the retained responses is 95, against $2.2 \times 10^3$ for the seven responses. Any cutoff between 9.28 and 26.9 retains the same five responses. A cutoff of 5 would have gone one step further and removed the baseline-corrected intensity as well, leaving four nearly uncorrelated responses (Table 1, last column).

Table 1. Stepwise variable reduction by variance inflation factor (VIF). VIFs are computed from the pooled replicate covariance of the paired differences (3160 degrees of freedom) of the responses remaining at each step; at each step the response with the largest VIF is removed if its VIF is at least 10, and the procedure stops when every VIF is below 10. Steps 1 to 3 start from 7, 6 and 5 responses. The column “Step 4 if using VIF ≥ 5” gives the VIFs of the four responses that would remain if the cutoff were 5, in which case the baseline-corrected summed peak intensity (VIF 9.28 at step 3) would also be removed; the outcome column refers to the cutoff of 10. —, removed at an earlier step.

| Response | Step 1 | Step 2 | Step 3 | Step 4 if using VIF ≥ 5 | Outcome |
| --- | --- | --- | --- | --- | --- |
| Nuclei.No.of.Objects.405nm | 1.09 | 1.09 | 1.09 | 1.07 | retained |
| gH.No.Obj.488nm | 252 | 12.8 | 8.96 | 1.36 | retained |
| gH.Total.2.Area.488nm | 30.5 | 26.9 | — | — | removed at step 2 |
| gH.TotTot.Int | 20.7 | 19.4 | 1.52 | 1.26 | retained |
| gH.Total.2.Peak.Int.488nm | 343 | — | — | — | removed at step 1 |
| gH.Total.2.Peak.Int.Bsln.488 | 30.0 | 9.54 | 9.28 | — | retained |
| gH.Med.2.Peak.Int.488nm | 4.11 | 1.47 | 1.39 | 1.17 | retained |

Because the largest retained VIF, 9.28, is close to the cutoff, the retention of the baseline-corrected intensity depends on the covariance used, whereas the removal of the first two responses does not. Applied to the covariance of the 216 paired differences of the target control, whose VIFs are of the same order (316 for the summed peak intensity and 203 for the object count), the same procedure removes the same two responses in the same order; the VIFs of the object count and the baseline-corrected intensity are then both 10.4, just above the cutoff, and the baseline-corrected intensity is removed at a third step. On the 108 target-control wells of source plate A, the procedure retains the same five responses. On source plate B alone, it removes the object count at a third step and keeps the baseline-corrected intensity, the two being near-duplicates of each other. The two responses removed are close to arithmetic combinations of retained ones, the summed peak intensity of the object count and the baseline-corrected intensity, and the infected area of the total integrated intensity, so little information that the retained responses do not carry is lost; the infected area remains in the analysis as a single-response comparator.

The cutoff of 10 was chosen because it reduces the high collinearity among the seven responses, as described above, while keeping the similarity of the target direction between the two source plates. The cosine between the two source-plate directions is 0.942 on the five responses retained at the cutoff of 10 (Figure 3c), close to the 0.957 obtained with all seven responses (Figure 3d). The stricter cutoff of 5 does not keep this similarity: on the four responses that it retains, the cosine falls to 0.768 (Figure 3e). The cutoff of 10 was therefore used for variable reduction in all subsequent analyses.

## 3.3 Direction of projection and interpretation of its coefficients

Along the direction estimated from the five retained responses, the target control is still separated from the negative control better than by any one response, and much better than by the two major responses (Figure 3a). On source plate A, the SSMD of the target control along the target direction is −2.40 (95% confidence interval −2.72 to −1.97; bias-corrected −2.32), the largest in magnitude over all linear combinations of the five responses, against single-response SSMDs of −2.02 for the object count, −1.43 for the baseline-corrected intensity, −1.12 for gH.TotTot.Int and −1.07 for the nuclear count, and of −1.81 and −1.55 for the summed peak intensity and the infected area, which are no longer in the set. On source plate B, it is −2.12 (−2.41 to −1.73; bias-corrected −2.05), against −1.70 for the object count, −1.20 for the baseline-corrected intensity, −0.63 for the nuclear count and −0.14 for gH.TotTot.Int. The margin over the object count alone is 0.38 on source plate A, where the confidence interval still includes −2.02, and 0.42 on source plate B. On the AUROC scale, the target direction gives 0.992 (95% confidence interval 0.976 to 0.997; bias-corrected 0.990) on source plate A and 0.983 (0.958 to 0.992; bias-corrected 0.980) on source plate B, against 0.978 and 0.955 for the object count and 0.869 and 0.556 for gH.TotTot.Int. A target-control well thus falls below the negative-control mean of its plate with a probability above 0.98 along the direction, whereas on the primary endpoint it does so little more often than by chance on source plate B. The observed proportions of target-control wells below the negative reference agree with these values: 0.991 on both source plates along the direction, and 0.917 and 0.454 for gH.TotTot.Int.

Plate by plate, the target-control contrast measured along the direction is also more stable than on the single responses (Figure 3b): its plate-level SSMD ranges from −2.33 to −0.88 and is negative on all twelve plates, including the three on which gH.TotTot.Int shows no effect, although these values are in sample, since the direction was estimated from the same wells. The corresponding plate-level AUROC ranges from 0.812 to 0.990 along the direction (median 0.946; Mann–Whitney estimates 0.815 to 0.988), against 0.408 to 0.969 on gH.TotTot.Int (median 0.686), where it is below 0.5 on three plates. The direction itself is also consistent between the two source plates: the cosine between the two source-plate directions is 0.942 on the scale of the pooled standard deviations (Figure 3c), and each source-plate direction is close to the direction estimated from all twelve plates (0.977 and 0.992).

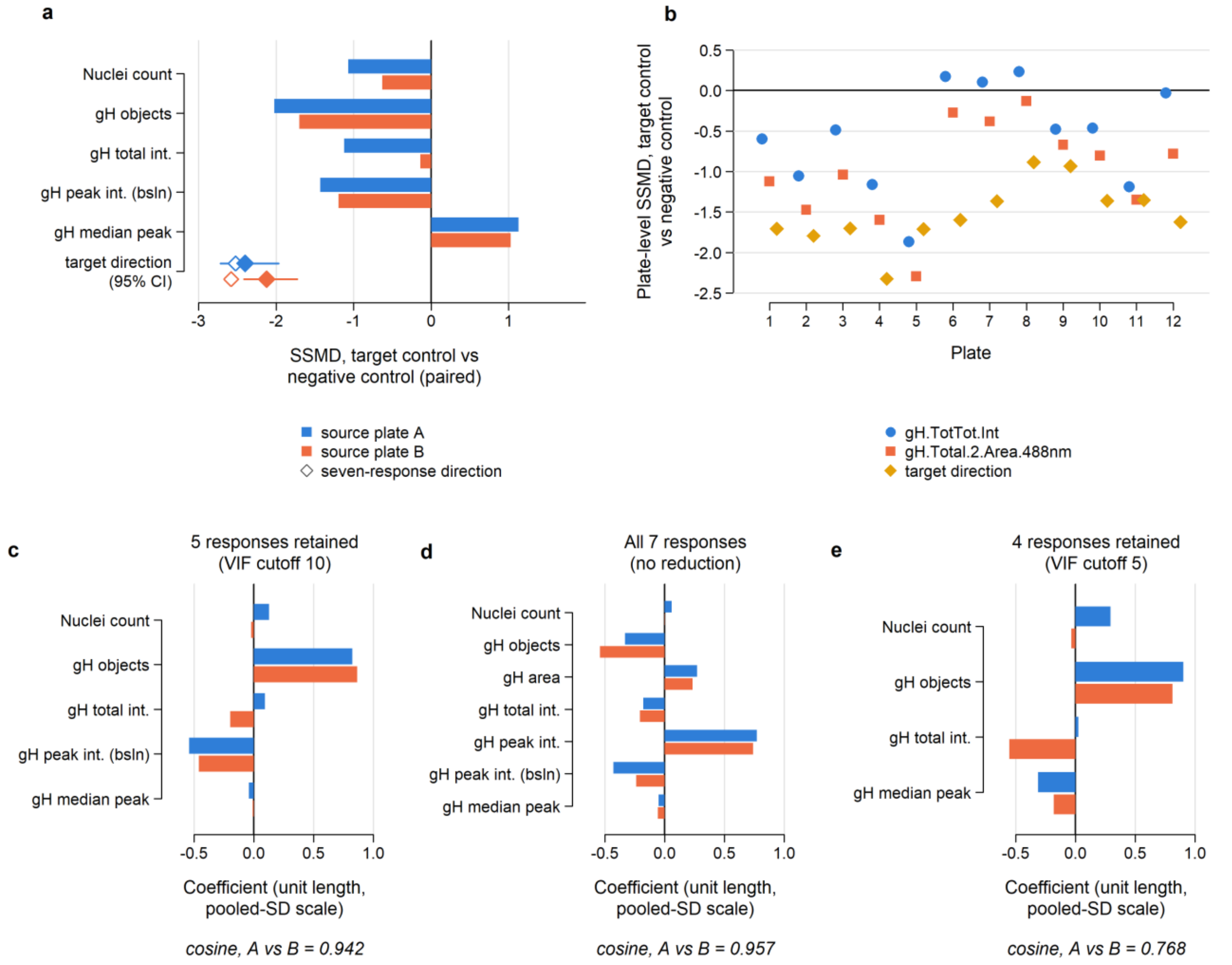

Figure 3. The target direction on the five responses retained after variable reduction, and its coefficients on three response sets. (a) SSMD of the target control against the negative control on each retained response alone (bars) and along the target direction of each source plate, whose magnitude is the maximal SSMD, with its exact 95% confidence interval (filled diamonds); open diamonds give the maximal SSMD along the seven-response direction. (b) Plate-level SSMD of the target control against the negative control on gH.TotTot.Int and gH.Total.2.Area.488nm and along the source-plate target direction. (c–e) Coefficients of the target direction for the two source plates on (c) the five responses retained at the VIF cutoff of 10, in the same row order as a, (d) all seven responses and (e) the four responses retained at a VIF cutoff of 5, on the scale of the pooled standard deviations of the paired differences and normalized to unit length; the direction is oriented so that the target control has a negative score, the same sign as on the two major responses. The cosine between the two source-plate directions is given below each panel; colors as in a. An SSMD of −1, −2 or −3 corresponds to an SSMD-derived AUROC of 0.841, 0.977 or 0.9987 under normality of the linear score.

The coefficients of the two directions (Figure 3c) show how the individual responses contribute to the projected score. The object count has the largest coefficient on both source plates (0.83 on source plate A and 0.87 on source plate B). Because the direction is oriented so that the target control has a negative score, a positive coefficient on a response that the target control lowers, or a negative coefficient on a response that it raises, moves a well towards the target phenotype; the object count, which the target control lowers more than any other response (Figure 3a), contributes in this way on both source plates. The baseline-corrected intensity has the second-largest coefficient, and it is negative on both source plates (−0.54 and −0.46) although the target control lowers this response (SSMD −1.43 and −1.20). It thus acts as a suppressor: it is correlated with the object count at 0.923 in the pooled replicate covariance, so subtracting part of it removes replicate variation from the object count while removing less of the target-control shift, which is larger on the object count (2.60 and 1.88 pooled standard deviations) than on the baseline-corrected intensity (1.94 and 1.30). The coefficients of the other three responses are small, 0.13 and −0.02 for the nuclear count, 0.09 and −0.20 for gH.TotTot.Int, and −0.04 and −0.01 for the median peak intensity, although the target control shifts the nuclear count and the median peak intensity by single-response SSMDs of −1.07 and 1.13 on source plate A and of −0.63 and 1.03 on source plate B (Figure 3a). The coefficients are therefore not proportional to the single-response SSMDs: each coefficient reflects what its response adds to the separation of the target control given the other four responses. The two source-plate directions have the same two leading coefficients with the same signs and differ mainly in the small coefficient of gH.TotTot.Int, whose target-control SSMD is −1.12 on source plate A and −0.14 on source plate B; each siRNA is scored along the direction of the source plate on which it was tested (Section 2.5).

The target direction is one projected direction, fixed in advance and shared by every siRNA tested on the same source plate. Approach 2 instead tests each siRNA against the null hypothesis of no difference from the negative control, and for that test the maxSSMD direction, $S^{-1}$ times the siRNA's own mean paired difference, is estimated separately for every siRNA. Approach 2 therefore generates many projected directions, one for each of the 632 tested siRNAs, each describing the combination of responses along which that siRNA departs most from the negative control. These directions are diverse: on the scale of the pooled standard deviations, the cosine between an siRNA's own direction and the target direction ranges from −0.98 to 0.99 (median −0.50), exceeds 0.9 for only 41 siRNAs and is negative for 427, that is, for two siRNAs in three the direction of greatest departure points away from the target phenotype. The typical siRNA lowers the nuclear count by about one pooled standard deviation, the baseline-corrected intensity by 0.8 and the object count by 0.5, and leaves the median peak intensity unchanged, whereas the target control lowers the object count more than the baseline-corrected intensity and raises the median peak intensity. A score along an siRNA-specific direction measures how strongly an siRNA differs from the negative control in any respect, whereas a score along the target direction measures how strongly it differs in the specific way that the target control does.

### 3.4 SSMD-based hit selection

Hits were selected at two cutoffs from the SSMD classification of effect sizes [11], SSMD $\leq -3$ (very strong effects) and SSMD $\leq -2$ (strong effects), which correspond to SSMD-derived AUROCs of at least 0.9987 and 0.9772, each combined with a mean difference $\leq -\log_2(1.2)$, a reduction of at least 1.2-fold (Table 2, Figure 4). Four major results stand out.

Table 2. SSMD-based hit selection on the five retained responses, at SSMD ≤ −3 and SSMD ≤ −2, each combined with mean ≤ $-\log_2(1.2)$. Negative values denote a reduction or target-like change. Control SSMD: 216 target-control wells versus plate negative-control means. FDR: from the exact sign-flip permutation null, assuming all 632 siRNAs are null. FDR among top-20: at the twentieth-ranked siRNA passing the fold-change cutoff. Last two rows: all seven responses, for reference.

| **Score** | **Control SSMD (95% CI)** | **Control AUROC (95% CI)** | **SSMD ≤ −3, mean ≤ $-\log_2(1.2)$** | | **SSMD ≤ −2, mean ≤ $-\log_2(1.2)$** | | **FDR among top-20** |
|---|---|---|---|---|---|---|---|
| | | | **Number of Hits** | **FDR** | **Number of Hits** | **FDR** | |
| gH.TotTot.Int | −0.612 (−0.757, −0.466) | 0.730 (0.679, 0.775) | 4 | 5.1% | 17 | 6.4% | 6.5% |
| gH.Total.2.Area.488nm | −1.036 (−1.200, −0.870) | 0.850 (0.808, 0.885) | 5 | 5.3% | 20 | 6.1% | 6.1% |
| Target direction, approach 1 | −2.112 (−2.327, −1.847) | 0.983 (0.968, 0.990) | 25 | 2.4% | 60 | 2.7% | 2.2% |
| maxSSMD, approach 2 | −1.886 (−2.107, −1.662) | 0.970 (0.952, 0.982) | 206 | 2.0% | 287 | 2.2% | 1.8% |
| *Approach 1, seven responses* | *−2.359 (−2.579, −2.058)* | *0.991 (0.980, 0.995)* | *14* | *1.6%* | *22* | *1.6%* | *1.6%* |
| *Approach 2, seven responses* | *−1.949 (−2.175, −1.721)* | *0.974 (0.957, 0.985)* | *171* | *1.9%* | *218* | *2.0%* | *1.8%* |

First, approach 1 yields a larger SSMD, many more hits and a much lower false discovery rate than either major response alone. Along the target direction the target control has an SSMD of −2.11 (95% confidence interval −2.33 to −1.85), against −0.61 on gH.TotTot.Int and −1.04 on the infected area. The corresponding AUROCs are 0.983 (0.968 to 0.990) against 0.730 and 0.850: a target-control well falls below the negative-control mean of its plate with a probability of 0.98 along the target direction but of only 0.73 on the primary endpoint, and the observed proportions of the 216 wells that do so are 0.995, 0.685 and 0.861. At SSMD $\leq -3$, approach 1 selects 25 siRNAs against 4 and 5 on the two single responses, and at SSMD $\leq -2$ it selects 60 against 17 and 20 (Figure 4a–c). The gain in hits is not bought with more false discoveries: the estimated FDR of approach 1 is 2.4% and 2.7% at the two cutoffs, less than half of the 5.1% to 6.4% of the single responses, and among the 20 top-ranked siRNAs it is 2.2% against 6.5% and 6.1%. Even at the less stringent cutoff SSMD $\leq -2$, the FDR of approach 1 stays below that of either single response at SSMD $\leq -3$.

Second, approach 2 selects many more hits than approach 1 although its SSMD for the target control is smaller. Approach 2 selects 206 siRNAs at SSMD $\leq -3$ and 287 at SSMD $\leq -2$, about 8 and 5 times as many as approach 1, at estimated FDRs of 2.0% and 2.2%, whereas the target control scores −1.89 under approach 2 against −2.11 under approach 1 (AUROC 0.970 against 0.983). The smaller control SSMD is expected, because the target direction is by construction the direction along which the target control is best separated from the negative control. The larger number of hits follows from the way the two approaches project. Approach 1 projects every siRNA onto one direction, that of the target control, and selects only siRNAs that change the responses in that way. Approach 2 projects each siRNA onto its own maxSSMD direction and therefore accommodates all directions: any reproducible departure from the negative control can be selected. These directions are diverse (Section 3.3); for two siRNAs in three, the direction of greatest departure points away from the target phenotype, and such siRNAs project weakly onto the target direction. Accordingly, approach 2 recovers about half to two thirds of the hits of approach 1 (13 of 25 and 39 of 60) and adds siRNAs that differ from the negative control in other respects, including 44 up-regulated hits against 12 for approach 1 (Figure 4c, d).

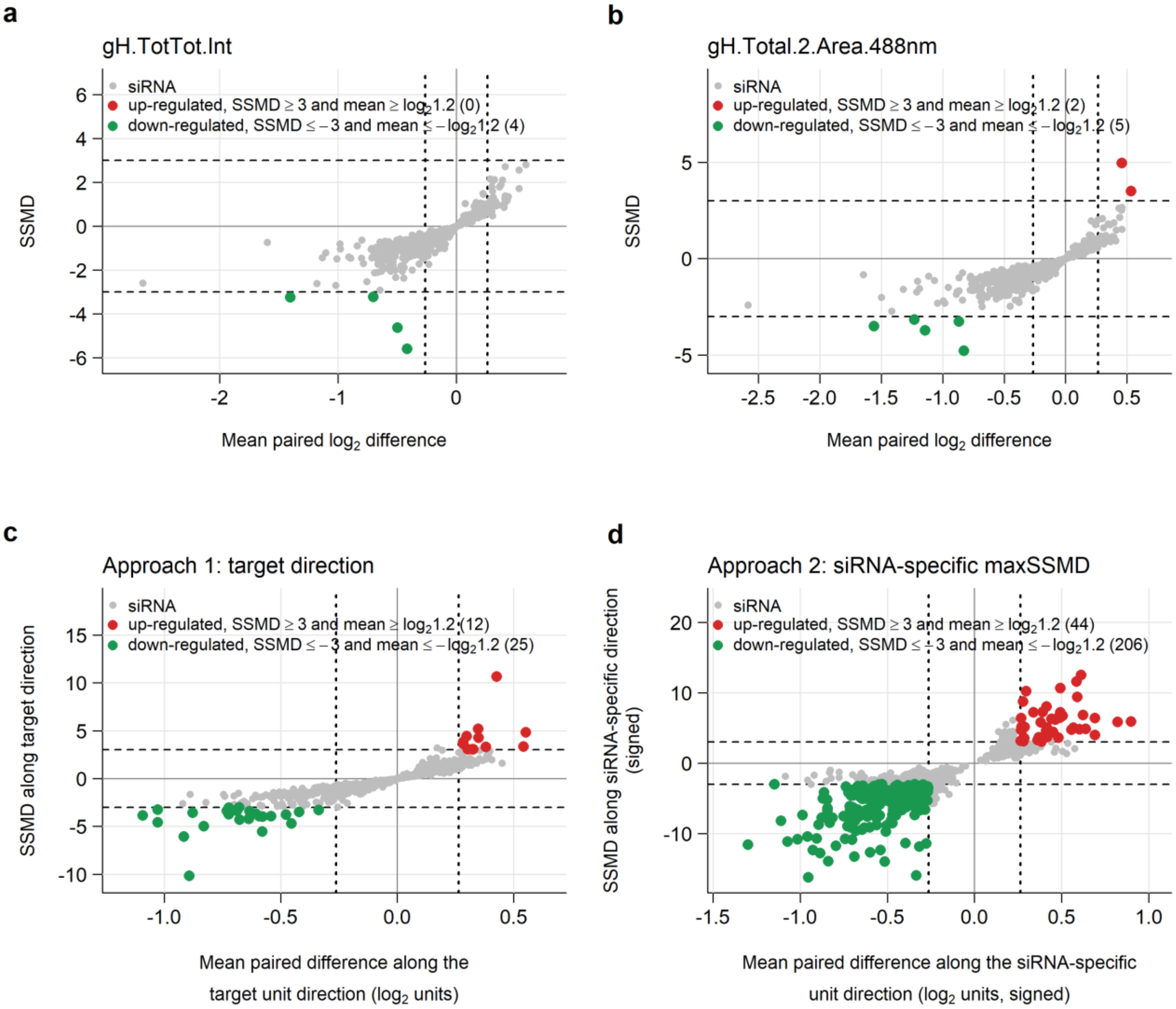

Figure 4. Dual-flashlight plots on the five responses retained after variable reduction. SSMD of Table 2 against the mean paired difference for each siRNA on (a) gH.TotTot.Int, (b) gH.Total.2.Area.488nm, (c) approach 1, along the source-plate target direction, on which a target-like change is negative, and (d) approach 2, along each siRNA's own maxSSMD direction, signed by the change in gH.TotTot.Int. Directions are normalized to unit length on the $\log_2$ scale, and the SSMD and the mean are computed from each siRNA's six paired differences along the direction. Green points are down-regulated hits (SSMD $\leq -3$ and mean $\leq -\log_2(1.2)$) and red points up-regulated hits (SSMD $\geq 3$ and mean $\geq \log_2(1.2)$), with their numbers given in each legend; the down-regulated hits are those of Table 2. Dashed horizontal lines mark SSMD = $\pm 3$ (SSMD-derived AUROC 0.9987) and dotted vertical lines the fold-change cutoffs $\pm\log_2(1.2)$.

Third, in this high-content screening study, reducing collinearity increases the number of hits although the seven-response set gives a slightly larger SSMD for the target control. With all seven responses, the control SSMD is −2.36 for approach 1 and −1.95 for approach 2, against −2.11 and −1.89 on the five retained responses. Yet the five responses select more siRNAs with both approaches: 25 against 14 at $SSMD \leq -3$ and 60 against 22 at $SSMD \leq -2$ for approach 1, and 206 against 171 and 287 against 218 for approach 2 (Table 2). For approach 1, the reason lies in the fold-change cutoff. The seven-response direction is a contrast with weights of opposite sign on near-duplicate responses, so a change along it is small even when it is highly consistent: the mean projected difference of the target control is only −0.20, smaller in magnitude than the cutoff of 0.263, and the fold-change cutoff removes 14 of the 28 siRNAs that reach $SSMD \leq -3$ and 50 of the 72 that reach $SSMD \leq -2$. Along the five-response direction the mean projected difference of the target control is −0.60, and the cutoff removes none of the 25 siRNAs at $SSMD \leq -3$ and 3 of the 63 at $SSMD \leq -2$. The reduction preserves the ranking of the siRNAs (Spearman correlation 0.97 between the two approach 1 scores), and 12 of the 14 and 19 of the 22 seven-response hits are retained. The estimated FDR of approach 1 is somewhat higher after the reduction (2.4% and 2.7% against 1.6%, the smallest attainable value) but remains less than half that of the single responses.

Fourth, the SSMD-derived AUROC grades siRNAs that a rank-based AUROC cannot distinguish. With six replicates, the empirical AUROC of an siRNA, the proportion of its six projected differences that are below zero, takes only seven values, and it equals 1 for every selected hit. It also equals 1 for many siRNAs that are not selected: among the siRNAs that pass the fold-change cutoff, all six differences lie below zero for 78 on gH.TotTot.Int, 99 on the infected area, 119 under approach 1 and 327 under approach 2, of which only 4, 5, 25 and 206 reach $SSMD \leq -3$ and 17, 20, 60 and 287 reach $SSMD \leq -2$. The SSMD, and with it the SSMD-derived AUROC, separates these siRNAs by how far their six differences lie from zero relative to their spread: under approach 1, the 94 siRNAs with six negative differences that fall short of SSMD $\leq -3$ have a median SSMD-derived AUROC of 0.966, against at least 0.9987 for the 25 hits.

## 4. Discussion

This analysis carries the maximized SSMD of a linear combination from QC to hit selection. In a VZV siRNA confirmatory screen, stepwise elimination on the VIF removed two of seven imaging responses, and a direction fixed by the target control on the five retained responses separated the target control from the negative control better than any single major response, on both source plates. Used with an SSMD cutoff and a fold-change cutoff of 1.2, it selected at SSMD $\leq -3$ five to six times as many siRNAs as the two major single responses, at less than half of their estimated false discovery rates. A direction fitted to each siRNA selected many more, because it responds to any departure from the negative control. Both results rest on pairing each siRNA well with the controls on its own plate and on judging hits by effect size and fold change rather than by significance against the exact null.

As in the two companion articles [16, 17], SSMD and its linked AUROC were read together, and they describe different things: AUROC says how well a score ranks a perturbation against the negative reference, and SSMD says how large the difference is relative to its variability. For the target control, the gain from combining responses is plain on the AUROC scale: the probability that a target-control well falls below the negative-control mean of its plate rose from 0.73 on the primary endpoint to 0.98 along the target direction. For hit selection, the AUROC scale is compressed where the decisions are made, since SSMD $\leq -2$ and SSMD $\leq -3$ correspond to AUROC $\geq 0.9772$ and AUROC $\geq 0.9987$ under normality, AUROC $\geq 0.944$ and AUROC $\geq 0.975$ when the difference is symmetric and unimodal, and AUROC $\geq 0.889$ and AUROC $\geq 0.951$ when it is unimodal [16]. A rank-based AUROC from six replicates equals 1 for every hit and for many siRNAs that are not hits. SSMD is therefore the working scale for selection, and the SSMD-derived AUROC supplies its probabilistic reading and its link to the metrics reported for machine-learning classifiers [14, 15]. The identity $AUROC = \Phi(SSMD)$ assumes a normal score; for the target control, the observed proportions agreed with it.

The two approaches answer different questions. Approach 1 is the natural tool when a target control defines the phenotype of interest. Approach 2 is the natural tool when the question is open: it detects any consistent departure from the control, but its directions may point away from the target phenotype. Both differ from the existing multivariate scores proposed for hit selection in high-content screens. Distance scores such as Hotelling’s $T^2$ and Mahalanobis-type distances are unsigned magnitudes scaled by a pooled or control covariance [6-8]; the plug-in maximal SSMD of approach 2 is such a distance, but approach 2 then projects each siRNA’s paired differences on its direction and reports a signed SSMD scaled by the siRNA’s own replicate variation, with a fold change along the same direction. Similarity scores rank treatments by the shape of their profile relative to that of a reference perturbation [6], irrespective of its magnitude and consistency, both of which approach 1 measures. A detailed theoretical, simulation-based and empirical comparison of maxSSMD with these existing approaches to hit selection in high-content screens is beyond the scope of this article and will be reported separately.

The study has limitations. It rests on one screen of twelve plates with six replicates per siRNA, so the SSMD of each siRNA, and the AUROC derived from it, rests on five degrees of freedom, and the exact sign-flip null bounds the estimated false discovery rate below by 1/64. The pooled covariance assumes one replicate covariance for all siRNAs, the uncertainty of the target direction is not propagated into the scores of the siRNAs, and the VIF cutoff of 10 is a convention [21]: the largest retained VIF, 9.28, lies just below it, and a regularized covariance [23] is an alternative that keeps all responses. The SSMD and fold-change cutoffs are likewise conventions. No orthogonal validation of the hits is available, so the comparison of the scores rests on how they treat the target control and on their estimated false discovery rates rather than on confirmed biology. Generality should be established on further screens, including public collections with known perturbations [24, 25].

In summary, the maximized SSMD extends from QC to hit selection in replicated high-content screens, with one effect-size scale and its linked AUROC serving both steps. After near-duplicate responses are removed, a direction fixed by a target control selects more target-like hits at a lower estimated false discovery rate than either major response, and a direction fitted to each siRNA provides an omnibus screen whose hits require further characterization.

## Declaration of Conflicting Interests

The author declares no competing interests.

## Funding

This work was supported by National Institutes of Health awards GM156679, DK135111 and AG084180, the University of Kentucky Barnstable Brown Diabetes and Obesity Center, and the University of Kentucky Diabetes and Obesity Research Priority Area.

## Use of generative AI

Generative AI tools were used to assist with language editing, manuscript reorganization and coding. The author reviewed and edited all generated material and takes full responsibility for the content of the manuscript.